# Turning AI success on human benchmarks into cognitive discovery

Vanessa Hadid[1,2], Antoine Bellemare-Pépin[1,3], Thomas L. Griffiths[4], and Karim Jerbi[1,4,5]

[1] Department of Psychology, Université de Montréal, Montréal, QC, Canada
[2] McGill University Health Centre, McGill University, Montréal, QC, Canada
[3] Bard College, Annandale-on-Hudson, NY, USA
[4] Departments of Psychology and Computer Science, Princeton University, Princeton, NJ, USA
[5] UNIQUE Centre, Québec Neuro-AI Research Centre, Montréal, QC, Canada

***AI systems are increasingly succeeding on tests of mathematics, reasoning and creativity, while the urgent need to understand their behaviour is driving advances in mechanistic interpretability. This convergence creates an opportunity for behavioural science and cognitive neuroscience. A high score records an outcome, but does not by itself reveal the process that generated it, as identical solutions may arise through different routes. We argue that by combining tools for probing model computations with established experimental methods, we can investigate those routes in humans and AI, using both their similarities and differences to generate new hypotheses about cognition.***

In 2025, an advanced version of Gemini Deep Think achieved gold-medal standard at the International Mathematical Olympiad [1]. Other systems have also made striking progress on tasks involving general reasoning, medical diagnosis, legal analysis and creative generation. Such achievements naturally lead us to ask which capacities, if any, remain uniquely human. Yet that question can obscure a more fundamental one: what capacities does success on these tests actually require? Investigating how humans and machines arrive at their answers could change how we interpret performance in both.

Clarifying what success requires goes beyond making tests harder. As AI scores rise, projects such as Humanity’s Last Exam and FrontierMath have introduced more demanding benchmarks. Humanity’s Last Exam brings together challenging questions across academic disciplines [2], while FrontierMath comprises unpublished mathematical problems that can require hours or days of expert work [3]. In November 2026, Anthropic reported that Claude Fable 5.2 achieved 74.2% accuracy on Humanity’s Last Exam with tools [4]. As of 4 December 2026, Epoch AI recorded 95.1% for the same model on the revised FrontierMath tiers 1–3 (v2), in evaluations allowing Python execution [5]. These efforts help distinguish increasingly capable systems, while new problems reduce the risk of prior exposure during training. But difficulty alone cannot establish which capacities a task requires. To address that question, we also need tests designed to distinguish competing explanations for how an answer was reached.

Psychologists have long asked what justifies interpreting a test score as evidence of an underlying ability. This is the question at the heart of construct validity, as Cronbach and Meehl explained in their classic account of psychological testing [6]. AI offers a new experimental setting in which to examine such interpretations. When a model demonstrably reproduces human behaviour through an alternative process, it shows that the originally assumed process is not necessary for that behaviour in the model under the tested conditions. It does not establish how humans produce that behaviour, but identifies an alternative explanation to test in people. This applies not only to successful performance but also to systematic patterns of errors and variability. Consider how people judge the probability of an event.

Asked repeatedly, their estimates tend to vary most for events they rate as roughly even odds. One explanation is that people mentally sample possible outcomes and combine that evidence with prior knowledge. Zhu and Griffiths found a similar pattern in language models and proposed that it could arise from implicit Bayesian inference in autoregressive models trained for next-word prediction [7]. This possibility raises a fresh question about people: what are the relative contributions of sampling possible outcomes and drawing more directly on statistical regularities learned from experience to probability judgments? Comparable manipulations of task conditions in humans and AI can help distinguish alternative strategies and identify where they break down.

Our recent work comparing human and AI performance on a creativity task offers a concrete starting point for this approach [8]. We administered the Divergent Association Task (DAT) [9] to 100,000 human participants and a wide range of large language models. Validated in humans, this brief measure of divergent creativity asks for ten English nouns as different in meaning as possible. Its simple instructions and automated scoring of semantic distance make it well suited to human–AI comparisons. Several models surpassed average human performance. Crucially, in GPT-3.5 and GPT-4, performance changed with the instructed strategy. Encouraging words with varied etymological origins increased scores, whereas requesting opposite meanings reduced them [8]. These effects suggest specific hypotheses. Encouraging such variation in words may broaden the search across conceptual categories, whereas requesting opposites may favour words that share a context, such as “day” and “night”, and therefore receive lower semantic-distance scores. Although these interventions do not establish the internal processes responsible, model interpretability could help investigate the proposed mechanisms and identify additional ones to test in people. Do higher human scores likewise depend on searching broadly, switching between categories or avoiding closely associated words? Can encouraging or disrupting these strategies produce the predicted changes?

Social reasoning shows why a high score does not always imply better understanding. Imagine a guest asking the host, “Who painted this ugly picture?” when the host painted it. The wording suggests that the guest does not know who the artist is; that lack of knowledge is what makes the remark a social faux pas. Across the situations examined by Strachan and colleagues, similar clues made “no” the expected answer whenever participants were asked whether the speaker knew the relevant fact [10]. LLaMA2-70B gave this answer more consistently than humans and therefore scored higher. But was the model truly better at inferring what the speaker knew, or simply more inclined to answer “no”? To test this, the researchers used stories in which the speaker appeared not to know the relevant fact, appeared to know it, or where this remained unclear. Human responses tracked these differences. LLaMA2-70B also responded to evidence of ignorance, but when the story suggested that the speaker did know, its responses were not reliably different from when the story left this uncertain. Its original advantage therefore partly reflected a tendency to assume ignorance rather than a more general ability to track what others know. The broader lesson is that a higher score can reflect a response strategy that happens to fit the test, rather than a deeper understanding of what the test is meant to measure.

These examples show how changing a task can distinguish explanations for a score. The next step is to investigate the computations that produce it. Recent work on theory of mind illustrates this shift, moving beyond whether language models answer belief questions correctly to investigate how information about others’ beliefs is represented and retrieved within the model [11]. The emerging field of mechanistic interpretability seeks to explain model behaviour by identifying the internal computations and representations that contribute to it [12]. As a language model processes a task, patterns of activity emerge across its artificial neurons. We can identify patterns associated with particular information or behaviours, then intervene while the model produces its response. One approach captures such a pattern as a direction, or vector, in the model’s internal activity. Adding or subtracting activity along that direction allows us to test its influence without retraining the model or changing the prompt. Other interventions temporarily silence selected components or replace their activity with activity recorded under another condition. A similar experimental logic has a long history in neuroscience. A precisely timed pulse of transcranial magnetic stimulation over human visual cortex can disrupt letter recognition [13], and mice can learn to detect optogenetic activation of a small population of cortical neurons and use it to guide their choices [14]. The question is whether selectively altering activity changes behaviour in the predicted way. With appropriate controls, these interventions can test whether an internal pattern contributes causally to performance.

Recent work illustrates the potential of this approach. Sofroniew and colleagues used mechanistic interpretability techniques to identify internal representations associated with emotion concepts in a large language model and investigate their influence on behaviour [15]. Amplifying a representation associated with “desperation” increased the likelihood that the model implemented a cheating workaround on a coding task. While this does not imply that the model experiences desperation, it shows that an identifiable internal representation can causally influence how it pursues an objective. Supporting a specific explanation also requires showing that the effects reflect selective modulation of the proposed process rather than nonspecific changes in model behaviour.

Beyond providing tools for causal intervention, behavioural science and cognitive neuroscience offer theoretical frameworks for identifying candidate computations in AI and predicting how their manipulation should affect behaviour [16]. This approach does not require assuming that analogous processes are implemented in the same way in brains and AI models [17]. Nor does it require AI systems to be accurate models of human cognition to be scientifically informative. Even when the underlying computations differ, investigating them can reveal previously overlooked explanations for human behaviour. The opportunity is to make this exchange reciprocal, using interventions in models to generate predictions that can be tested in people.

Returning to our divergent creativity study illustrates how this exchange could work. Similar DAT scores could arise from generating a larger pool of candidate words or from more effectively selecting among fewer candidates. Mechanistic interpretability could help identify and separately manipulate computations supporting generation and evaluation, then test whether these interventions produce different responses to targeted assistance. Relative to unaided revision, supplying additional candidate words should preferentially improve performance when generation is impaired, whereas flagging overly similar pairs, such as “piano” and “violin”, should preferentially improve performance when evaluation is impaired. If controlled interventions establish these contrasting patterns in models, we could test the resulting predictions in people with comparable DAT scores. With independent behavioural validation, this approach could reveal different balances of generation and evaluation concealed by the same score.

Whether a strategy identified in a model also contributes to human performance is an empirical question. Mineault and colleagues use the term *cognitive dark matter* for aspects of human cognition that shape behaviour yet are difficult to infer from behavioural outcomes alone and remain underrepresented in current AI training data and benchmarks [18]. They propose collecting additional evidence about cognitive processes through methods such as eye-tracking, think-aloud protocols and combined neural and behavioural measurements. In our creativity task, the words a participant considers and then discards could be as informative as those they keep. Such measurements could complement interventions in AI models by providing independent evidence about the processes underlying human performance. Even when these processes differ across humans and AI, identifying where and why they diverge can itself contribute to cognitive discovery.

To put this approach into practice, we recommend that human–AI comparisons making claims about cognitive processes be organized around competing explanations of performance, with explicit predictions about when those explanations should lead to different outcomes. Behavioural experiments can test these predictions; where model internals are accessible, mechanistic interpretability can guide targeted interventions to test the causal contribution of candidate computations. Where a human analogue is plausible, the resulting hypotheses can then be examined in people. Sharing task variants, intervention procedures and predictions alongside scores would make benchmark results a cumulative resource for testing explanations. Rather than viewing AI success on human benchmarks as a threat to human distinctiveness, we can use it to advance discovery by combining tools for probing AI with behavioural science and cognitive neuroscience to better understand the mechanisms of cognition.